\documentclass[]{pasj02} 
\usepackage[switch,mathlines]{lineno} 

\newcommand{\AXJ}{AX\,J1910.7$+$0917 }

\jyear{2026}
\Received{}
\Accepted{}

\graphicspath{{./}{figures/}}

\begin{document} 
\title{Prominent Flares from the Slowest Rotating X-ray Pulsar AX\,J1910.7$+$0917 Detected by XRISM/Xtend}

\author{
 Marina \textsc{Yoshimoto},\altaffilmark{1,2}\altemailmark\orcid{0009-0005-0819-0819} \email{marinayoshimoto5@gmail.com} 
 Tomokage \textsc{Yoneyama},\altaffilmark{3}\orcid{0000-0002-2683-6856}
 Toshihiro \textsc{Takagi},\altaffilmark{1}
 Megumi \textsc{Shidatsu},\altaffilmark{1}\orcid{0000-0001-8195-6546}
 Hironori \textsc{Matsumoto},\altaffilmark{2,4}
 Teruaki \textsc{Enoto},\altaffilmark{5,6}\orcid{0000-0003-1244-3100}
 and 
 Mutsumi \textsc{Sugizaki}\altaffilmark{7}\orcid{0000-0002-1190-0720}
}
\altaffiltext{1}{Graduate School of Science and Engineering, Ehime University, 2-5 Bunkyo-cho, Matsuyama, Ehime 790-8577, Japan}
\altaffiltext{2}{Department of Earth and Space Science, Graduate School of Science, The University of Osaka, 1-1 Machikaneyama, Toyonaka, Osaka 560-0043, Japan}
\altaffiltext{3}{Institute of Space and Astronautical Science (ISAS), Japan Aerospace Exploration Agency (JAXA), 3-1-1 Yoshinodai, Chuo-ku, Sagamihara,
Kanagawa 252-5210, Japan}
\altaffiltext{4}{Forefront Research Center, Graduate School of Science, The University of Osaka, 1-1 Machikaneyama, Toyonaka, Osaka 560-0043, Japan}
\altaffiltext{5}{Department of Physics, Graduate School of Science, Kyoto University, Sakyo-ku, Kyoto, Kyoto 606-8502, Japan}
\altaffiltext{6}{Center for Advanced Photonics, RIKEN, Wako, Saitama 351-0198, Japan}
\altaffiltext{7}{Advanced Research Center for Space Science and Technology, Kanazawa University, Kakuma, Kanazawa, Ishikawa 920-1192, Japan}



\maketitle
%
%
%
\begin{abstract}
We present spectral and timing analyses of an X-ray outburst from the high-mass X-ray binary AX\,J1910.7$+$0917, detected during a continuous two-week observation from April to May 2024 with Xtend onboard XRISM.
\AXJ is known as the slowest X-ray pulsar,  with a pulsation period of $(\sim3.62\pm0.01)\times 10^{4}\,{\rm s}$ ($\sim10$ hours), and has been reported to exhibit
large luminosity variations exceeding two orders of magnitude from past observations.
The obtained outburst light curve revealed that the X-ray activity continued for $\gtrsim 9.5$ days,  including several prominent flares, each lasting $\sim0.7$ days.
The luminosity reached up to $1\times10^{36}\,{\rm erg}\,{\rm s}^{-1}$ at the flare peak, which is more than two orders of magnitude higher than that before the outburst.
The coherent pulsation was detected with a period of  $(3.66\pm0.01)\times 10^{4}\,{\rm s}$, using data minimizing flaring activity, suggesting that the pulsar has spun down since the previously reported value.
The X-ray spectrum was well reproduced by an absorbed power-law model with an Fe K emission line. 
These variability and spectral characteristics are consistent with those of typical wind-fed supergiant X-ray binaries, and the extremely slow pulsar rotation  can be explained by a quasi-spherical settling accretion scenario.
\end{abstract}
%
%
%
%
\section{Introduction}
\label{sec:intro}
Accreting compact objects consisting of a neutron star or a black hole and a mass-donating stellar companion often exhibit powerful transient X-ray events, which provide important clues for understanding physical mechanisms of explosions, accretion, and ejection that occur under strong gravitational  and/or magnetic fields. 
High mass X-ray binaries (HMXBs), accompanied with OB-type massive stars, are major members of these objects (reviewed by \cite{2017SSRv..212...59M, 2019NewAR..8601546K, 2023hxga.book..143F}). 
Most HMXBs known so far are classified into two groups: supergiant X-ray binaries (SgXBs) and Be X-ray binaries (BeXBs).
Their X-ray activities are largely determined by the stellar companion.
While SgXBs show rapid variability in various timescales, including flare-like events,
BeXBs usually exhibit transient outbursts lasting from a week to several months.
Also, whereas typical classical SgXBs known since the early stage of X-ray astronomy (such as Vela X-1 and Cen X-3) have persistent X-ray activity, some SgXBs discovered more recently are found to exhibit sporadic short-duration outbursts.
They are named Supergiant Fast X-ray Transients  (SFXTs; \cite{2005A&A...444..221S, 2006ApJ...646..452S, 2006ESASP.604..165N}).
The origin of the peculiar behavior of SFXTs is still under debate.
\par
\AXJ is a Galactic X-ray source discovered by the ASCA Galactic Plane Survey \citep{2001ApJS..134...77S}, and then the object has been observed by XMM-Newton, INTEGRAL, and Chandra in over 15 years so far \citep{2011A&A...526A.122P, 10.1093/mnras/stx1105}.
The X-ray spectrum can be represented by  an absorbed power-law model  with an absorption column density $N_\mathrm{H}\sim 6\times 10^{22}$ cm$^{-2}$, a photon index $\Gamma\sim 1.5$, and an Fe K emission line at $\sim 6.4$ keV.   
This agree with the typical X-ray spectrum of HMXBs.
The time variability further suggests that it may belong to the SgXB subclass.
The stellar companion is identified as a B-type star, but its luminosity class remains uncertain \citep{2013A&A...555A.115R}.
The source distance is estimated to be $16.0\,{\rm kpc}$ for a supergiant (B0I) case and $5.3\,{\rm kpc}$ for a Be-type (B0V) case.
Assuming the distance of $\sim10-16$ kpc, the observed X-ray flux corresponds to a luminosity range from $\lesssim10^{34}$ to $10^{36}\,{\rm erg}\,{\rm s}^{-1}$ \citep{2011A&A...526A.122P, 10.1093/mnras/stx1105}. 
\par
The coherent pulsation of \AXJ with a period of $P=36200\pm110\,{\rm s}\,(1\sigma)$ was first reported in the Chandra ACIS timing survey \citep{10.1093/mnras/stw1897}, and later confirmed by the refined analysis \citep{10.1093/mnras/stx1105}.
The results indicate that the object is the slowest X-ray pulsar.
Pulsars with such extremely slow rotation periods are very rare, and therefore their evolutionary process is of considerable interest. 
\citet{10.1093/mnras/stx1105} discussed a quasi-spherical settling accretion scenario based on the limited observation data.
\par
The X-Ray Imaging and Spectroscopy Mission (XRISM), launched on September 7, 2023 \citep{10.1093/pasj/psaf023},  carries two scientific instruments: the X-ray microcalorimeter Resolve \citep{10.1117/1.JATIS.11.4.042023} and the soft X-ray imaging telescope Xtend \citep{10.1093/pasj/psaf011,10.1093/pasj/psaf030}. 
Xtend is characterized by one of the largest fields-of-view (FoVs) among currently operating X-ray telescopes, covering $38\farcm5\times38\farcm5$.
To take advantage of this capability, the XRISM/Xtend Transient Search (XTS) project was initiated to search for X-ray transients in the Xtend data outside of the Resolve FoV ($3\arcmin\times3\arcmin$), including region surrounding the primary target \citep{tsuboi2025xrism}.
The search process runs immediately after downloading the telemetry data for each satellite communication path.
Once a transient is detected and recognized to have scientific significance, the information is distributed via the Astronomer's Telegram.
\par
In the XRISM Performance Verification (PV) operation phase, XTS serendipitously detected a significant outburst from \AXJ on April 28, 2025 \citep{2024ATel16607....1Y}, when a two-week observation of the supernova remnant W49B was carried out \citep{2025ApJ...988L..58X}. 
At the outburst peak, the X-ray flux reached $4\times10^{-11}\,{\rm erg}\, {\rm cm}^{-2}\, {\rm s}^{-1}$, comparable to the maximum previously reported \citep{10.1093/mnras/stx1105}. 
\par
In this paper, we present detailed spectral and timing analyses of the AX\,J1910.7$+$0917 outburst observed in April--May 2025, using the XRISM/Xtend data covering its entire outburst period.
We describe the observations and data reduction procedures in Section~\ref{sec:obsred} and present the image and the light curve in Section~\ref{sec:lc_img}. 
The spectral and timing analyses are presented in Sections~\ref{sec:spec} and \ref{sec:pulsation_features}, respectively. 
We discuss the obtained results and their possible interpretations in Section~\ref{sec:discussion}, and summarize our conclusion in Section~\ref{sec:conclusion}.
%
%
%
\section{Observations and Data Reduction} \label{sec:obsred}
The XRISM PV observations of W49B, which included the position of \AXJ within the Xtend FoV, were performed from 2024 April 23 to April 30 (ObsID: 300055010) and from April 30 to May 8 (ObsID: 300056010).  
Table~\ref{tab:obs} summarizes the observation logs. 
The source position was located outside of the Resolve FoV.
\par
The Xtend data were reduced using the standard analysis tools in HEASOFT version 6.35.1 and Calibration Database (CALDB) version 20241115. 
The total exposure of the two observations was 547.7\,ks.
We removed events associated with CCD flickering pixels using {\tt searchflickpix}, and extracted source and background events from a circular regions with a radius of $1\farcm5$ centered on the source position and from a source-free circular region with a radius $3\arcmin$ on the same CCD, respectively.
We then generated event files, images, light curves, and spectra using {\tt xselect}.
Exposure maps were calculated with {\tt xaexpmap}, redistribution matrix files (RMFs) with {\tt xtdrmf}, and ancillary response files (ARFs) with {\tt xaarfgen}. 
The spectra, RMFs, and ARFs from the two observations were combined using {\tt mathpha}, {\tt marfrmf}, and {\tt addrmf}, respectively. 
\par
For the pulsation search, we applied barycentric corrections to all event arrival times using {\tt barycen}, assuming that all X-ray photons originated from the direction of AX\,J1910.7$+$0917, $(\alpha, \delta)_{\rm J2000.0} =$ (\timeform{19h10m43s.6}, $+$\timeform{09D16'28''.9}).

\begin{table*}[htbp]
\tbl{Logs of XRISM/Xtend AX\,J1910.7$+$0917 observations}{%
\begin{tabular}{ccccc}
\hline
Date-OBS & Date-END & Mode & ObsID  & Net exposure$^{\ast}$ \\
\,[YYYY-MM-DD] & [YYYY-MM-DD] &&& [ks] \\
\hline\hline
2024-04-23 & 2024-04-30 & full-window & 300055010 & 272.7 \\
2024-04-30 & 2024-05-08 & full window & 300056010 & 275.0 \\
\hline
\end{tabular}}\label{tab:obs}
\begin{tabnote}
$^{\ast}$ Net exposure times after the data reduction.
\end{tabnote}
\end{table*}
%
%
%
\section{Image and Light curve}\label{sec:lc_img}
\begin{figure}[th]
\begin{center}
\includegraphics[width=80mm]{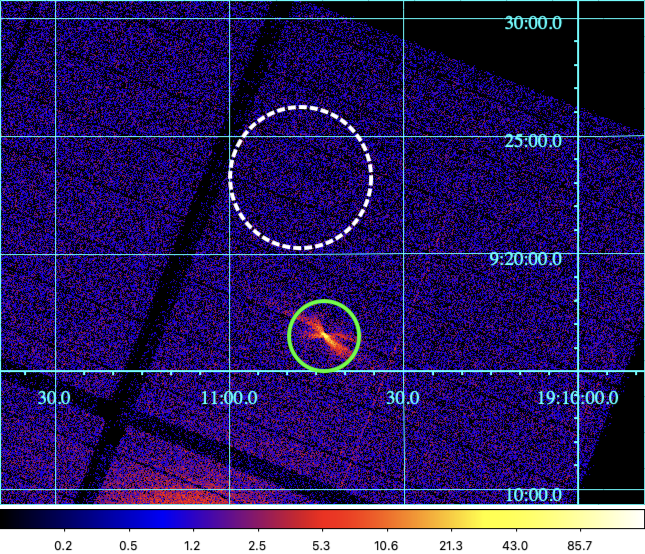}
\caption{
The Xtend $0.4-10\,{\rm keV}$ image of \AXJ during the outburst. 
The source region (green solid circle) and the background region (white dashed circle) are adopted on the same CCD chip.
The diffuse structure visible in the lower part of the image, extending from the lower CCD chip, originates from the outskirts of the supernova remnant W49B.
Alt text: The X-ray sky image around AX\,J1910.7$+$0917 with grids, and each region is marked with a circle.
The X-axis represents the right ascension, while the Y-axis represents the declination. 
\label{fig:img}}
\end{center}
\end{figure}

\begin{figure*}[th]
\begin{center}
\includegraphics[width=160mm]{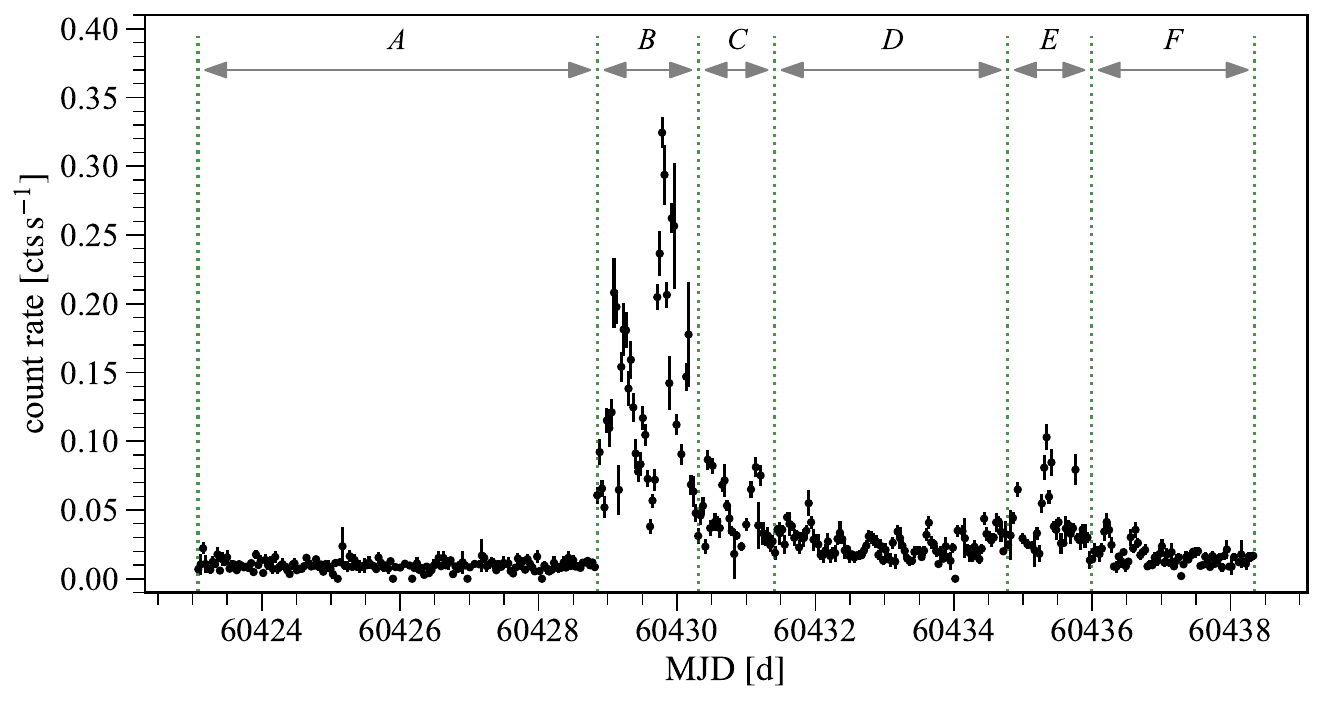}
\caption{
The Xtend light curve of \AXJ from 2024 April 23 (MJD: 60423) to 2024 May 8 (MJD: 60438) in $0.4-10\,{\rm keV}$, with 3 ks bins.
The background is not subtracted. Time segments {\it A--F} (defined in Table~\ref{tab:duration}) are marked by arrows.
Alt text: The light curve is divided into six segments, as indicated at the top. The X-axis shows the MJD [d], and the Y-axis is the count rate [cts\,s$^{-1}$]. 
\label{fig:lc_AXJ}}
\end{center}
\end{figure*}

Figure~\ref{fig:img} and Figure~\ref{fig:lc_AXJ} present the Xtend image in the 0.4--10 keV band obtained during the outburst and the corresponding light curve covering the entire observation, respectively. 
\AXJ suddenly underwent an outburst beginning on April 28 (MJD:\,60428; \cite{2024ATel16607....1Y}), which lasted at least $\sim$ 9.5\,days.  
This observation provides the longest continuous coverage of an outburst from this source, spanning from the onset of the outburst through its decay phase.
As shown in Figure~\ref{fig:lc_AXJ}, we divided the light-curve evolution into six time segments with different temporal properties. The time intervals and averaged count rates of these phases are summarized in Table~\ref{tab:duration}.
During the first $\sim 6$ days after the start of observation, the source intensity remained at a low level comparable to the background (segment~{\it A}). 
The source underwent a rapid rise in intensity, followed by several prominent flares on timescales of a few hours (segment~{\it B}). 
The average count rate in this segment was $0.127 \pm 0.002$ cts s$^{-1}$ (90\% confidence interval), 67 times higher than that in segment~{\it A}. 
The flare activity became less pronounced, although a few smaller flares were still observed (segment~{\it C}). The averaged count rate was $0.040 \pm 0.001$ cts s$^{-1}$ (90\% confidence level), a factor of three lower than that in segment~{\it B}.
As the flare activity further subsided, the variation likely associated with the coherent pulsation became clearly visible (segment~{\it D}). 
The source again exhibited renewed flare activity, characterized by small flares similar to those observed in segment~{\it C} (segment~{\it E}).
The flare activity diminished once again and the pulsation became apparent (segment~{\it F}). The count rate gradually declined toward the background level.
\par
\begin{table}[htbp]
  \tbl{Definitions and averaged count rates of the time segments}{%
  \begin{tabular}{cccc}
\hline														
Segment & START\,(MJD) & STOP\,(MJD) & Count rate$^{*}$ \\
& [d] & [d] & [cts s$^{-1}$] \\
\hline\hline
{\it A} & 60423.08 & 60428.85 & $(1.9\pm{0.2})\times10^{-3}$\\
{\it B} & 60428.85 & 60430.31 & $(1.27\pm{0.02})\times10^{-1}$\\
{\it C} & 60430.31 & 60431.41 & $(4.0\pm{0.1})\times10^{-2}$\\
{\it D} & 60431.41 & 60434.78 & $(1.8\pm{0.1})\times10^{-2}$\\
{\it E} & 60434.78 & 60435.99 & $(3.3\pm{0.1})\times10^{-2}$\\
{\it F} & 60435.99 & 60438.35 & $(7.3\pm{0.4})\times10^{-3}$\\
\hline
\end{tabular}}\label{tab:duration}
\begin{tabnote}
$^{*}$ Background-subtracted count rates in the 1.0–9.5 keV energy range, with 90\% errors.
\end{tabnote}
\end{table}
%
%
%
\section{Spectral Modeling} \label{sec:spec}
We performed spectral modeling using XSPEC version 12.15.0f \citep{1996ASPC..101...17A}.
We used the Xtend spectrum in $1.0-9.5\,{\rm keV}$ and adopt the $C$-statistics \citep{1976A&A....52..307C} for statistical tests. No significant source emission was detected below 1.0 keV. 
We adopted the solar abundance table by \citet{2000ApJ...542..914W}. 
Throughout this section, the source luminosity is calculated assuming a distance of 16.0\,kpc for AX\,J1910.7$+$0917 \citep{2013A&A...555A.115R}.
The errors on the spectral parameters are quoted at the 90\,\% confidence level,  unless otherwise stated.
\par
\begin{figure}[htbp]
\begin{center}
\includegraphics[width=80mm]{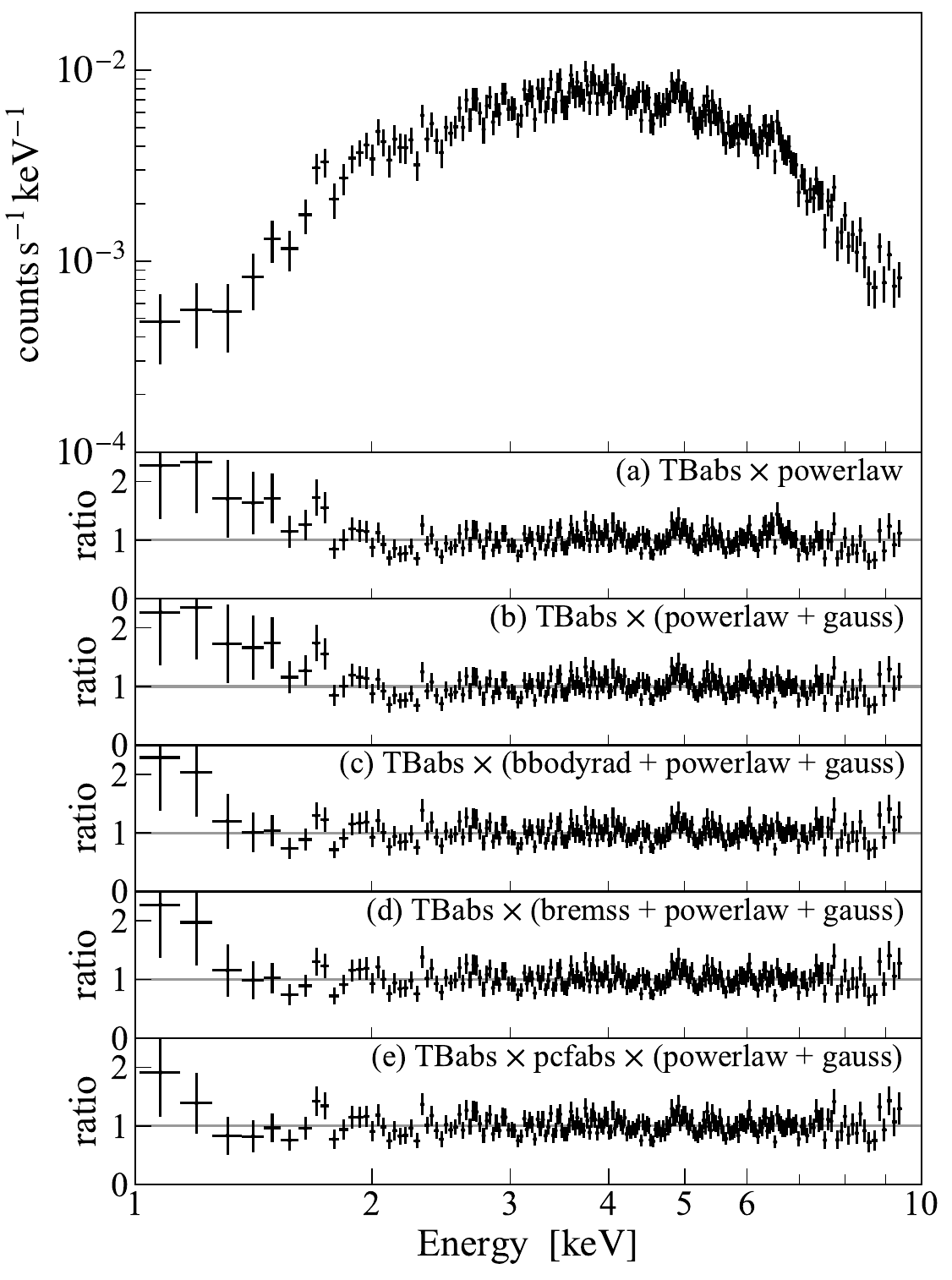}
\caption{
The time-averaged spectrum during the outburst (segment {\it B--F}) and the data versus model ratios with different models. 
Alt text: The figure consists of six vertically arranged panels, all sharing the same X-axis, which represents Energy in [keV]. 
The top panel displays the data spectrum, with the Y-axis labeled in [counts\,s$^{-1}$\,keV$^{-1}$]. The other panels, labeled (a) to (e), show the residuals from each corresponding model, presented as ratios.
\label{fig:spec_outburst}}
\end{center}
\end{figure}
We analyzed the time-averaged spectrum during the outburst (segment~{\it B--F}), which is shown in Figure~\ref{fig:spec_outburst}. We applied several different models to the spectrum as described below. 
Their best-fit parameters are summarized in Table~\ref{tab:spec_fit}. 
\par
We first adopted a simple absorbed power-law model (hereafter model a: {\tt TBabs$\times$powerlaw} in XSPEC) following previous works \citep{2011A&A...526A.122P,10.1093/mnras/stx1105}.
The model well reproduced the overall spectrum above 2\,keV, yielding a photon index of $\Gamma = 1.6 \pm 0.1$ although systematic residuals remained  below 2\,keV. 
The absorption column density $N_{\rm H}$ was estimated to be $(5.6\pm{0.3})\times10^{22}\,{\rm cm}^{-2}$, which is much higher than the total Galactic absorption column of $1.47 \times 10^{22}\,{\rm cm}^{-2}$ \citep{2016A&A...594A.116H} in the direction of the source.
\citet{2011A&A...526A.122P} reported the detection of the Fe K emission line at $\sim6.4\,{\rm keV}$ in the XMM-Newton spectrum of \AXJ obtained in 2004. 
To examine its presence in the Xtend data, we added a Gaussian component to model (a) (model b: {\tt TBabs$\times$(powerlaw+gauss)} in XSPEC) and fit the spectrum. 
This model marginally improved the fit quality by $\Delta C=-14.6$ for $\Delta {\rm d.o.f.}=-3$, compared to model (a). The line-center energy, the line width, and the equivalent width were estimated to be $E=6.53_{-0.11}^{+0.10}\,{\rm keV}$, $\sigma=0.15_{-0.09}^{+0.13}\,{\rm keV}$, and $EW=0.10\pm{0.06}\,{\rm keV}$, respectively.
\par
To account for the residuals below 2\,keV, we added a blackbody component associated with emission from the NS surface (model c: {\tt TBabs$\times$(bbodyrad+powerlaw+gauss)}), as is sometimes observed in NS X-ray binaries. Compared to model~(a), the inclusion of this component improved the fit by $\Delta C=-46.6$ for $\Delta {\rm d.o.f.}=-5$.
The temperature and radius of the emission region of the blackbody component were derived as $0.14\pm{0.02}\,{\rm keV}$ and $5_{-3}^{+9}\times10^2\,{\rm km}$, respectively.
This radius is considerably larger than the typical NS radius ($\sim10\,{\rm km}$),
suggesting that this component may represent the soft excess originating from an extended emission region outside the NS surface, rather than from the NS surface itself.
We found that the residuals below 2 keV can also be mitigated with a thermal bremsstrahlung component (model d: {\tt TBabs$\times$(bremss+powerlaw+gauss)}) or a partial-covering absorption model (model e: {\tt TBabs$\times$pcfabs$\times$(powerlaw+gauss)}), yielding fit qualities nearly identical to that obtained with model (c). We obtained the best-fit plasma temperature of $0.19\pm{0.04}\,{\rm keV}$ for the bremsstrahlung component and $N_{\rm H}=(6\pm{1})\times10^{22}\,{\rm cm}^{-2}$ with a covering fraction of $0.8\pm{0.1}$ for the partial covering absorption component.
The detailed discussion of spectral components is beyond the scope of this work.
\par
\begin{figure*}[th]
\begin{center}
\includegraphics[width=160mm]{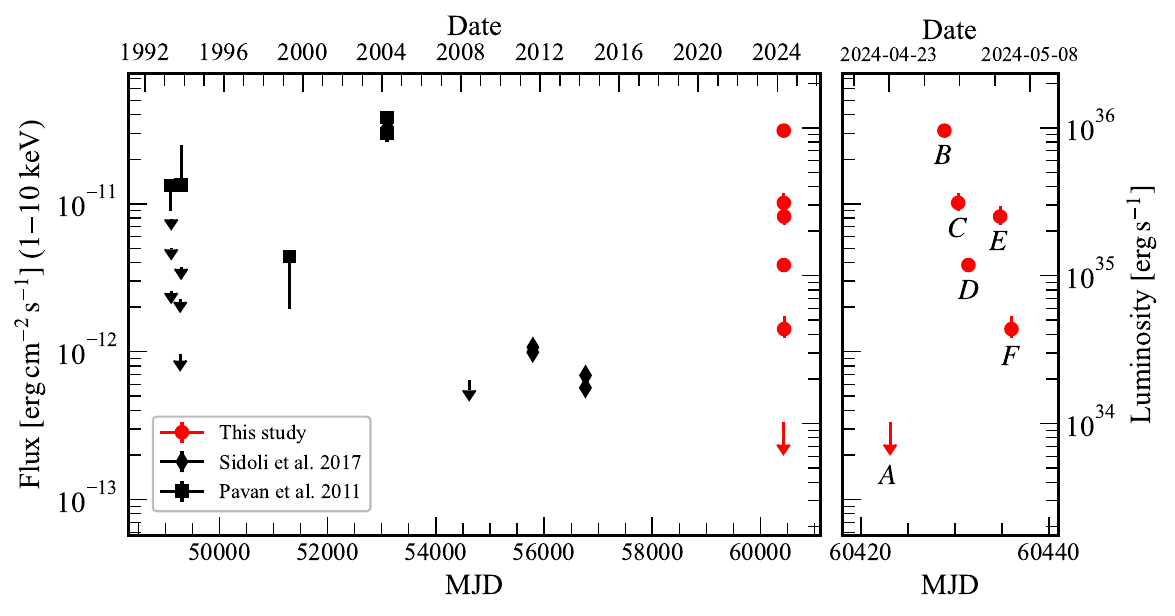}
\caption{
Long-term unabsorbed flux and luminosity evolution of \AXJ from 1993 to 2024 (left), and its enlarged view around the XRISM epoch (right). The red circular points represent this work (segment~{\it A--F}), while the black square and diamond points are from \citet{2011A&A...526A.122P} and \citet{10.1093/mnras/stx1105}, respectively.
We have corrected the data points from \citet{2011A&A...526A.122P} for absorption to obtain unabsorbed flux.
The MJD values represent the start times of the observations or segments.
The luminosities are calculated using an assumed distance of 16.0 kpc.
Alt text: Two horizontally arranged panels display the light curves. The X-axis is the MJD, and the corresponding date is written at the top. The Y-axis is the Flux [erg\,cm$^{-2}$\,s$^{-1}$] (1$-$10\,keV), and the corresponding luminosity is indicated on the right side.
\label{fig:long_flux}}
\end{center}
\end{figure*}
\begin{figure*}[th]
\begin{center}
\includegraphics[width=160mm]{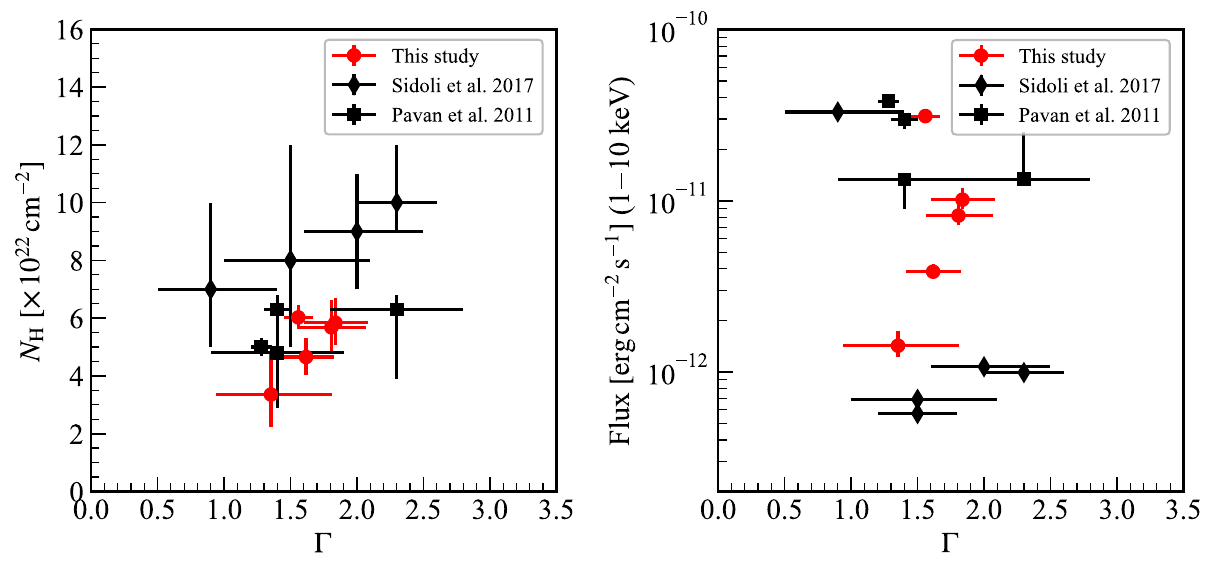}
\caption{
The relation between the photon index and the absorption 
column density of the {\tt TBabs} model (left), and between the photon index and the unabsorbed flux. The data point from segment~{\it A} of XRISM/Xtend has been excluded.
The markers and colors are identical to those in Figure~\ref{fig:long_flux}.
Alt text: Two panels are displayed horizontally. Both X-axes represent the photon index, while the Y-axis shows the absorption column density [$\times$10$^{22}$\,cm$^{-2}$] for the left panel and the flux [erg\,cm$^{-2}$\,s$^{-1}$] (1$-$10\,keV) for the right panel.
\label{fig:long_param}}
\end{center}
\end{figure*}

Next, we analyzed the spectra for the individual segments to investigate the spectral and luminosity evolution of AX\,J1910.7$+$0917. We utilized model (a) in this analysis. Best-fit parameters are summarized in Table~\ref{tab:spec_fit_eachsegment}. 
For the segment~{\it A} spectrum, we report only upper limits on the flux and luminosity, because the observed signal may be affected by background contamination.
The $\Gamma$ values were consistent across all segments within their 90\% errors, and the $N_{\rm H}$ values also remained almost constant during the outburst. The luminosity changed by more than 2 orders of magnitude, from $<1\times10^{34}\,{\rm erg}\,{\rm s}^{-1}$ at the minimum (segment~{\it A}) to $(9.6\pm{0.5})\times10^{35}\,{\rm erg}\,{\rm s}^{-1}$ at the maximum (segment~{\it B}). 
Figure~\ref{fig:long_flux} shows the long-term luminosity evolution of \AXJ from 1993 to 2024, including our XRISM results and previous results reported by \citet{2011A&A...526A.122P} and \citet{10.1093/mnras/stx1105}. 
Prior to the XRISM observation, the luminosity varied between $\leq10^{34}\,{\rm erg}\,{\rm s}^{-1}$ and $1\times10^{36}\,{\rm erg}\,{\rm s}^{-1}$, consistent with the luminosity range observed with Xtend.
In Figure~\ref{fig:long_param}, we compare the trends 
between $N_{\rm H}$, $\Gamma$, and the luminosity derived from the Xtend data, with those reported in the previous studies. 
While some scatters are present, no strong correlation is evident among these parameters within the currently available data.
\par
%
%
%
\begin{table*}[htbp]
  \tbl{Best-fit parameters for the time-averaged spectrum during the outburst (segment~{\it B--F})}{%
  \small
  \begin{tabular}{ccccccc}
\hline
Parameter & (a) & (b) & (c) & (d) & (e) \\
\hline\hline
$N_{\rm H, tbabs}$\,[$\times10^{22}\,{\rm cm}^{-2}$] & $5.6\pm{0.3}$ & $5.7\pm{0.3}$ & $7.1_{-0.6}^{+0.7}$ & $7.1_{-0.6}^{+0.8}$ & $3\pm{1}$ \\
$N_{\rm H, pcfabs}$\,[$\times10^{22}\,{\rm cm}^{-2}$] & $-$ & $-$ & $-$ & $-$ & $6\pm1$\\
$f$ & $-$ & $-$ & $-$ & $-$ & $0.8\pm{0.1}$ \\
$\Gamma$ & $1.6_{-0.0}^{+0.1}$ & $1.7\pm{0.1}$ & $1.9_{-0.1}^{+0.2}$ & $1.9_{-0.1}^{+0.2}$ & $2.0_{-0.1}^{+0.2}$ \\
$kT$\,[keV] & $-$ & $-$ & $0.14\pm{0.02}$ & $0.19\pm0.04$ & $-$ \\
$R_{\rm BB}$\,[km] & $-$ & $-$ & $5_{-3}^{+9}\times10^2$ & $-$ & $-$ \\
$E$\,[keV] & $-$ & $6.53_{-0.11}^{+0.10}$ & $6.54_{-0.11}^{+0.09}$ & $6.54_{-0.11}^{+0.09}$ & $6.54_{-0.10}^{+0.10}$ \\
$\sigma$\,[keV] & $-$ & $0.15_{-0.09}^{+0.13}$ & $0.15_{-0.08}^{+0.13}$ & $0.15_{-0.08}^{+0.13}$ & $0.15_{-0.09}^{+0.13}$ \\
$F_{1-10\,{\rm keV}}$\,[${\rm erg}\,{\rm cm}^{-2}\,{\rm s}^{-1}$] & $8.2_{-0.3}^{+0.4}\times10^{-12}$ & $(8.4\pm{0.4})\times10^{-12}$ & $4_{-2}^{+1}\times10^{-11}$ & $(5\pm{2})\times10^{-11}$ & $(1.1\pm{0.1})\times10^{-11}$ \\
$L_{1-10\,{\rm keV}}$\,[${\rm erg}\,{\rm s}^{-1}$] & $(2.5\pm{0.1})\times10^{35}$ & $2.6_{-0.2}^{+0.1}\times10^{35}$ & $1.1_{-0.4}^{+0.6}\times10^{36}$ & $1.4_{-0.5}^{+0.7}\times10^{36}$ & $3.2_{-0.3}^{+0.4}\times10^{35}$ \\
$C$-stat./d.o.f & 1469.6/1399 & 1455.0/1396 & 1423.0/1394 & 1422.8/1394 & 1421.5/1394 \\
\hline
 \end{tabular}}\label{tab:spec_fit}
\begin{tabnote}
  Models: {(a) \tt TBabs$\times$powerlaw}, {(b) \tt TBabs$\times$(powerlaw+gauss)}, {(c) \tt TBabs$\times$(bbodyrad+powerlaw+gauss)}, {(d) \tt TBabs$\times$(bremss+powerlaw+gauss)}, {(e) \tt TBabs$\times$pcfabs$\times$(powerlaw+gauss)}.
The quoted fluxes and luminosities are corrected for interstellar absorption (i.e., unabsorbed values). For model (e), the fluxes and luminosities are corrected for absorption by both {\tt TBabs} and {\tt pcfabs}.
The luminosities are calculated using an assumed distance of 16.0 kpc.
\end{tabnote}
\end{table*}
%
%
%
\begin{table*}[htbp]
  \tbl{Best-fit parameters for the spectra in the individual segments}{%
  \begin{tabular}{cccccccc}
\hline
Segment & $N_{\rm H, tbabs}$ & $\Gamma$ & $F_{1-10\,{\rm keV}}$ & $L_{1-10\,{\rm keV}}$ & $C$-stat./d.o.f\\
 & [$\times10^{22}\,{\rm cm}^{-2}$] & & [${\rm erg}\,{\rm cm}^{-2}\,{\rm s}^{-1}$] & [${\rm erg}\,{\rm s}^{-1}$] & \\
\hline\hline
\multicolumn{6}{c}{{(a) \tt TBabs$\times$powerlaw}}\\
{\it A} & $-$
& $-$
& $<3.3\times10^{-13}$ & $<1\times10^{34}$ & 776.1/899 \\
{\it B} & $6.0\pm{0.4}$ & $1.6_{-0.2}^{+0.1}$ & $3.1_{-0.1}^{+0.2}\times10^{-11}$ & $(9.6\pm{0.5})\times10^{35}$ & 1203.7/1289 \\
{\it C} & $5.8_{-0.7}^{+0.9}$  & $1.8_{-0.2}^{+0.3}$ & $1.0_{-0.1}^{+0.2}\times10^{-11}$ & $3.1_{-0.4}^{+0.5}\times10^{35}$ & 761.3/913 \\
{\it D} & $4.7_{-0.7}^{+0.6}$ & $1.6\pm{0.2}$ & $3.8_{-0.3}^{+0.5}\times10^{-12}$ & $(1.2\pm{0.1})\times10^{35}$ & 962.8/1157 \\
{\it E} & $5.7\pm{0.9}$ & $1.8_{-0.2}^{+0.3}$ & $8.2_{-1.0}^{+1.4}\times10^{-12}$ & $2.5_{-0.3}^{+0.4}\times10^{35}$ & 793.2/918 \\
{\it F} & $3.4_{-1.2}^{+1.3}$ & $1.4_{-0.5}^{+0.4}$ & $1.4_{-0.2}^{+0.3}\times10^{-12}$ & $4.4_{-0.6}^{+0.9}\times10^{34}$ & 660.7/782 \\
\hline
\end{tabular}}\label{tab:spec_fit_eachsegment}
\begin{tabnote}
The quoted fluxes and luminosities are corrected for interstellar absorption. 
The luminosities are calculated using an assumed distance of 16.0 kpc.
\end{tabnote}
\end{table*}
%
%
%
\section{Pulse Searches}\label{sec:pulsation_features}
\AXJ showed a coherent pulsation with a period of $\sim 10\,{\rm h}$ in previous works \citep{10.1093/mnras/stw1897, 10.1093/mnras/stx1105}. 
We searched for pulsation in the Xtend event data using the $Z^2$ periodogram method \citep{1983A&A...128..245B}, considering only the first harmonic. 
We did not account for the orbital modulation in our analysis, because the orbital parameters have not yet been determined.
The $1.0-9.5\,{\rm keV}$ data were adopted, as in the spectral analysis.
In this work, period uncertainties are roughly estimated from the half-width of the $Z^2$ peak at $\Delta Z^2=1$ level. Although this method does not provide a rigorous confidence interval, it gives a reasonable estimate of the uncertainty.
\par
We first merged the data from segments {\it B} to {\it F}, covering the outburst period, and conducted a pulse search over $P=0-70000$\,s with a resolution of $\Delta P=1\times10^{-2}\,{\rm s}$. 
The periodogram was primarily dominated by periods associated with instrumental operation (e.g., satellite orbital period) below $\sim10000\,{\rm s}$, but revealed a candidate pulsation feature around $P\sim3.7\times10^4\,{\rm s}$. 
We therefore performed a more detailed search within the range $P=30000-50000\,{\rm s}$ with a higher resolution of $\Delta P=1\times10^{-3}\,{\rm s}$, and identified a coherent pulsation with $P=(3.685\pm0.005)\times10^4\,{\rm s}$ at $Z^{2}=748$.
Large temporal discontinuities in the data, such as those caused by Earth occultation and the South Atlantic Anomaly, were not accounted for in the pulsation search.
\par
\begin{figure}[htbp]
\begin{center}
\includegraphics[width=80mm]{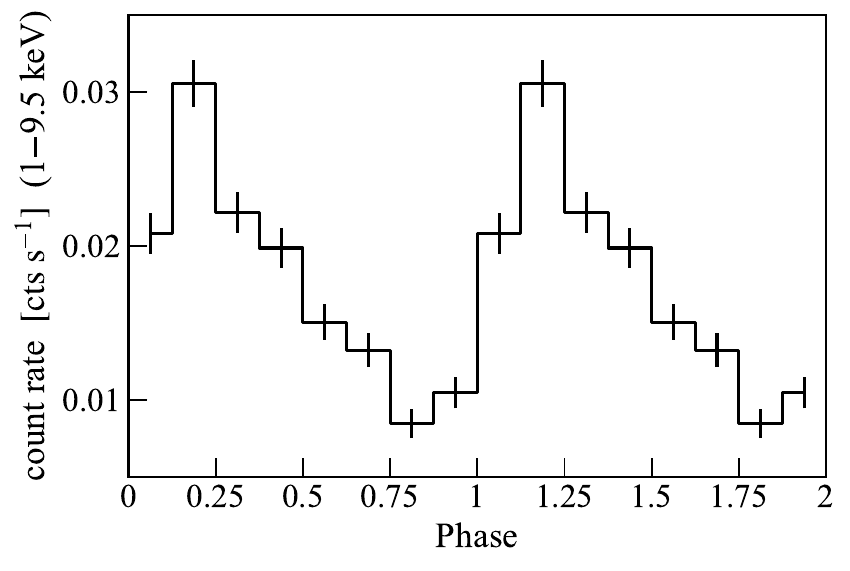}
\caption{
The background-corrected folded light curve with 8 bins per cycle during segment~{\it D}.
Alt text: A panel shows the folded light curve with two periods.
The X-axis shows the pulse phase, and the Y-axis shows the count rate [cts\,s$^{-1}$] (1$-$9.5\,keV). 
\label{fig:fdlc}}
\end{center}
\end{figure}
\begin{figure*}[th]
\begin{center}
\includegraphics[width=160mm]{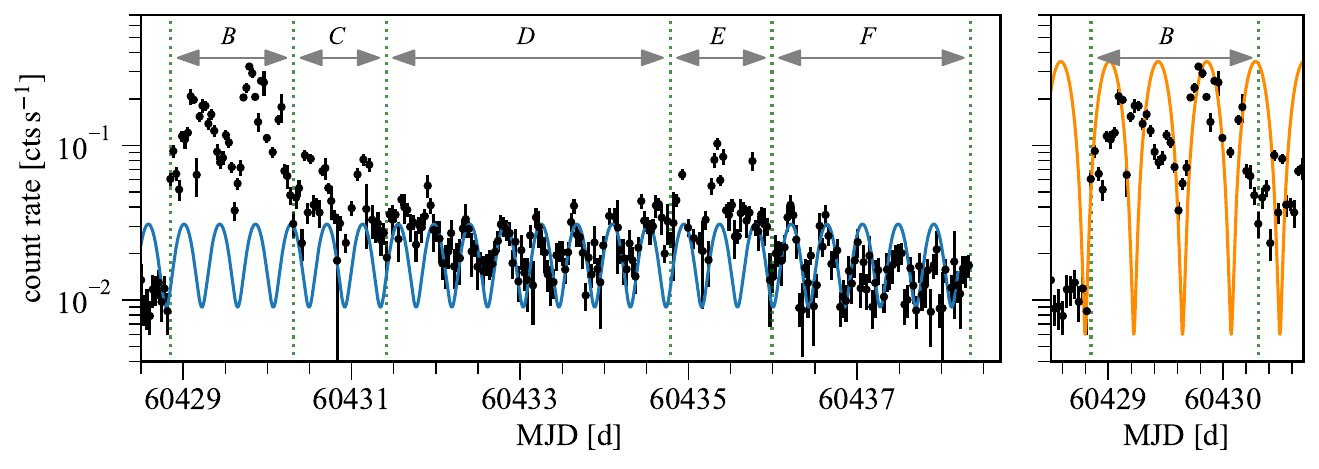}
\caption{ 
The same light curve as in Figure 1, showing segments {\it B}--{\it F} (left), and an enlarged view of segment {\it B} (right). 
The solid curves represent a sinusoidal model with the period determined from segments {\it D}$+${\it F} combined. 
The amplitude and mean count rate of the model have been adjusted in each panel to improve visibility.
Alt text: Two horizontal panels show the light curves with the overlaid pulsations. The X-axis is the MJD [d], and the Y-axis is the count rate [cts\,s$^{-1}$] on a logarithmic scale.
\label{fig:lc_pulse}}
\end{center}
\end{figure*}

We then tried a pulse search in each segment during both the quiescence (segment {\it A}) and the outburst.
Although Xtend observed \AXJ for the longest duration to date, each segment still contains only $\lesssim 10$ spin periods, which makes it challenging to determine $P$ precisely. 
We confirmed that no pulsation was detected in segment {\it A}. 
In segments {\it B}, {\it C}, and {\it E}, no significant coherent pulsations could be detected above the sidelobe levels of the corresponding observation window functions, owing to the short durations of these segments and strong aperiodic variability during the outburst.
In contrast, the pulsation was detected in segments {\it D} and {\it F}, with periods of $P=(3.76\pm0.03)\times10^4 \,{\rm s}$ at $Z^{2}=161$ and $P=(3.68\pm0.06)\times10^4 \,{\rm s}$ at $Z^{2}=74$, respectively. The folded light curve of segment {\it D} is shown in Figure~\ref{fig:fdlc}.
The curve is corrected by using the fraction of the averaged count rates between the source and the background. 
Note that each phase bin has an uncertainty of $\sim20\%$ due to the discontinuities in the data described above. 
We note that the difference between the spin periods of segments {\it D} and {\it F} may not be significant, given the systematic uncertainties associated with their short durations and the discontinuities in the data.
When we combined the events from the two segments, we obtained a period of $P=(3.66\pm0.01)\times10^4\,{\rm s}$ at $Z^{2}=202$.
In Figure \ref{fig:lc_pulse}, we overlaid the sinusoidal curve  
with this period on the light curve for segments {\it B}--{\it F}. 
The curve reproduces the observed fluctuations well in segments {\it D} and {\it F}. Segments {\it C} and {\it E} may also contain a coherent pulsation component, although this is less clear. In contrast, the variability in segment {\it B} appears to be strongly affected by the flare.
\begin{figure*}[htbp]
\begin{center}
\includegraphics[width=120mm]{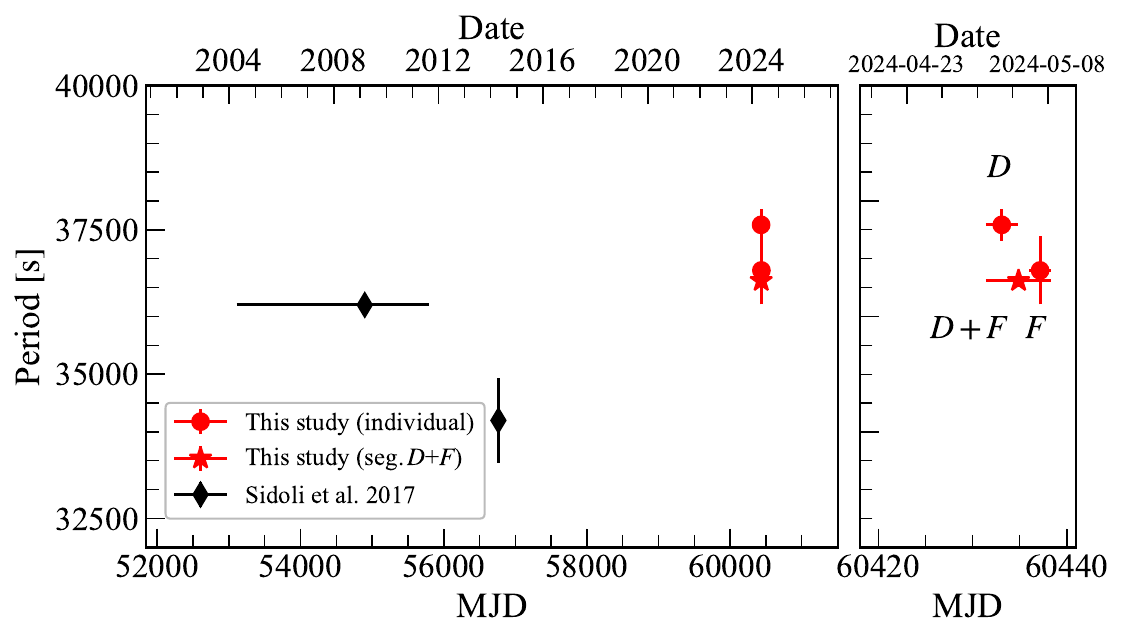}
\caption{
Long-term trend in the spin period of \AXJ with 1$\sigma$ error bars. The 2014 XMM-Newton observation was reported as a possible detection \citep{10.1093/mnras/stx1105} (left), and its enlarged view around XRISM epoch (right).
Alt text: Two panels are displayed horizontally. The X-axis represents MJD, with the corresponding date written at the top. The Y-axis represents the spin period [s].
\label{fig:longP}}
\end{center}
\end{figure*}
\par
The long-term evolution of $P$ of \AXJ is shown in Figure~\ref{fig:longP}. The period from segment~{\it D} obtained with  XRISM/Xtend is longer than those reported previously.
\citet{10.1093/mnras/stx1105} determined the spin period to be $P=36200\pm110\,{\rm s}\,(1\sigma\,\,{\rm error})$ by combining the 2004 XMM-Newton and 2011 Chandra observations.
Additionally, a marginal pulsation signal was reported in an XMM-Newton observation in 2014 (obsid:\,0724270101), with a period of $P=34200\pm2200\,{\rm s}\,(3\sigma\,\,{\rm error})$. 
These measurements suggest a spin-up trend between the combined 2004 and 2011 observations and the XMM-Newton observation in 2014, followed by a spin-down trend between the 2014 XMM-Newton observation  and the 2024 XRISM observation.
%
%
%
\section{Discussion} \label{sec:discussion}
\subsection{Characteristics as an HXMB pulsar}
\label{subsec:SFXT}
AX\,J1910.7$+$0917 is a Galactic HMXB that was first identified by ASCA in 1993. Although it has been observed many times by past X-ray missions, including INTEGRAL, XMM-Newton, and Chandra, its characteristic X-ray behavior, namely irregular flux variations by more than two orders of magnitude on timescales of years and coherent pulsations with an extremely long period of $=3.6\times 10^4$ s $\sim10$ h \citep{10.1093/mnras/stx1105}, has not yet been fully understood. 
Based on the identification of a B-type optical counterpart and its irregular X-ray activity, the system has been suggested to be a wind-fed SgXB located at a distance of 16.0 kpc rather than a BeXB \citep{2013A&A...555A.115R}. 
To explain its unusually long pulsation period, \citet{10.1093/mnras/stx1105} proposed a quasi-spherical settling-accretion scenario \citep{10.1111/j.1365-2966.2011.20026.x,Postnov:2013qI,Shakura:2018fQ} onto a slowly rotating neutron star. 
The X-ray spectrum, characterized by a power-law continuum with a photon index of $\Gamma\simeq 1.5$, heavy absorption of $N_\mathrm{H}\gtrsim 5\times 10^{22}$ cm$^{-2}$, and an Fe K$\alpha$ emission line at 6.4 keV, is also consistent with those of typical HMXBs.
\par
The present XRISM/Xtend observation of AX\,J1910.7$+$0917, 
which continuously covered the source for approximately two weeks during the PV observation of W49B, revealed the detailed profile of an X-ray outburst lasting $\gtrsim 9.5$ days. 
The obtained light curve showed two pronounced flare-like events, each lasting approximately $\sim0.7$\,days. Such flare activity is more commonly observed in wind-fed SgXBs than in BeXBs, consistent with the interpretation by \citet{2013A&A...555A.115R}.
Therefore, it is more reasonable to adopt the distance of 16.0\,kpc for AX\,J1910.7$+$0917.
In the timing analysis, coherent pulsations with periods of $(3.76\pm0.03)\times 10^4$ s in segment {\it D} and $(3.68\pm0.06)\times 10^4$ s in segment {\it F} were significantly detected. 
This firmly confirms the presence of the $3.62\times 10^4$ s pulsation that was previously detected only once in the combined 2004 XMM-Newton and 2011 Chandra observations, with a significance of $>3\sigma$ \citep{10.1093/mnras/stx1105}. 
The X-ray spectrum is well described by an absorbed power-law model with $\Gamma\simeq 1.5$, $N_\mathrm{H}\gtrsim 5\times 10^{22}$ cm$^{-2}$, and an Fe K$\alpha$ emission line around 6.4 keV, again consistent with previous observations.
\par
The long-term flux history from 1993 to the present XRISM observation in 2024 (Figure \ref{fig:long_flux}) indicates that the luminosity (assuming a distance of 16 kpc) 
reached a level comparable to the peak luminosity of the present outburst ($\sim 1\times10^{36}\,{\rm erg}\,{\rm s}^{-1}$) around 2004, but has otherwise remained at a much lower level of $\lesssim10^{35}\,{\rm erg}\,{\rm s}^{-1}$ and sometimes even below $\lesssim10^{34}\,{\rm erg}\,{\rm s}^{-1}$. 
This suggests that the duty cycle of the bright flaring activity is relatively low and that the source exhibits a luminosity dynamic range exceeding two orders of magnitude. Therefore, \AXJ is more likely to belong to the class of SFXTs, which are characterized by sporadic short-duration outbursts \citep{2018MNRAS.481.2779S}, rather than to the class of classical SgXBs, which typically exhibit persistent X-ray emission with luminosities of $\gtrsim 10^{35}\,{\rm erg}\,{\rm s}^{-1}$ \citep{2018A&A...610A..50P}.
%
\subsection{Quasi-spherical settling accretion as the origin of the outburst}\label{subsec:driving_mechanism}
Based on the observational characteristics described above, we now consider the accretion process responsible for the outburst of AX\,J1910.7$+$0917.
Under the disk accretion model of \citet{1979ApJ...234..296G}, the exceptionally long spin period of AX\,J1910.7$+$0917, the longest among known X-ray binary pulsars, implies an extremely strong surface magnetic field, as discussed by \citet{2014ApJ...786..127E} for 4U\,1954$+$319, the X-ray binary pulsar with the second-longest known spin period. In the case of AX\,J1910.7$+$0917, the measured spin period of $(3.7-3.8)\times10^{4}\,{\rm s}$ implies a surface magnetic field strength of $\gtrsim10^{15}\,{\rm G}$, placing it in the magnetar regime. Such a strong magnetic field is observationally rare among X-ray binaries.
Another possible accretion scenario is the gating mechanism, in which accretion is regulated by centrifugal and/or magnetic barriers 
\citep{2007AstL...33..149G,2008ApJ...683.1031B, 2016A&A...589A.102B}. 
However, this scenario has difficulty accounting for the exceptionally long spin period of \AXJ without invoking an unusually strong magnetic field. In contrast, as suggested by \citet{10.1093/mnras/stx1105},   
the quasi-spherical settling accretion mechanism \citep{10.1111/j.1365-2966.2011.20026.x,Postnov:2013qI,Shakura:2018fQ} naturally explains 
the long spin period without requiring the extremely strong magnetic field. This mechanism can also account for low-duty-cycle flaring activity like that seen in SFXTs (see \cite{Sidoli:2018+n} for a review).
\par
In the quasi-spherical settling accretion scenario, 
stellar wind captured within the Bondi radius forms a quasi-spherical shell above the NS magnetosphere because inefficient Compton cooling limits the plasma entry rate into the magnetosphere \citep{10.1111/j.1365-2966.2011.20026.x},
resulting in a low-luminosity state with $\sim10^{34}\,{\rm erg}\,{\rm s}^{-1}$ \citep{10.1093/mnras/stu1027}. 
Magnetic reconnection triggered by magnetized stellar wind can then induce the rapid infall of the accumulated plasma onto the NS, producing flares with luminosities above $10^{36}\,{\rm erg}\,{\rm s}^{-1}$ \citep{10.1093/mnras/stu1027,Shakura:2018fQ}.
Here, the Bondi radius $R_{\rm B}$ can be derived as
\begin{align}\label{eq:bondi}
R_{\rm B}=\frac{2GM_{\rm NS}}{v_{\rm w}^2}=3.7\times10^{10}v_{\rm 8}^{-2}\,{\rm cm},
\end{align}
where $v_{\rm w}$ is the velocity of stellar winds, standardized as ${v_8}\equiv v_{\rm w}/(1000\,{\rm km}\,{\rm s}^{-1})$, and $G$ is the gravitational constant.
The orbital velocity is usually 
much smaller than the wind velocity and can be neglected \citep{Shakura:2018fQ}.
The NS mass is assumed to be $M_{\rm NS}=1.4\,M_{\rm \odot}$, where $M_{\rm \odot}$ represents the solar mass. 
In this regime, the Alfv\'{e}n radius is derived as 
\begin{align}\label{eq:alfven}
R_{\rm A}\approx1.37\times10^{9}\left(\frac{\mu_{30}^{3}}{\dot{M}_{16}}\right)^{2/11}\,{\rm cm},
\end{align}
where the magnetic moment is $\mu_{30}\equiv\mu/(10^{30}\,{\rm G}\,{\rm cm^{3}})$, and the mass accretion rate is ${\dot{M}_{16}}\equiv\dot{M}/(10^{16}\,{\rm g}\,{\rm s}^{-1})$ 
\citep{Postnov:2013qI}.
We roughly estimate the accretion rate onto the NS as 
\begin{align}
\dot{M}=\frac{R_{\rm NS} L}{\eta\,GM_{\rm NS}}=
7.5\times10^{15}\,{\rm g}\,{\rm s^{-1}},
\end{align}
where $R_{\rm NS}=10\,{\rm km}$ is the NS radius, and $\eta=0.3$ is the radiative efficiency \citep{2014ApJ...786..127E}.
Here, we adopt a bolometric luminosity of $L=4.2\times10^{35}\,{\rm erg}\,{\rm s}^{-1}$, which is obtained by extending the energy range ($1-70\,{\rm keV}$) of the model fitting with a simple power-law model (a) during the outburst, assuming a distance of 16.0 kpc.
Assuming the typical magnetic field strength of $10^{12}\,{\rm G}$, the Alfv\'{e}n radius is derived as $R_{\rm A}=1.4\times10^{9}\,{\rm cm}$ from equation~(\ref{eq:alfven}), which is almost consistent with that from \citet{10.1093/mnras/stx1105}.
A typical wind velocity of B0.5 supergiants is $\sim1500\,{\rm km}\,{\rm s}^{-1}$ \citep{2018A&A...614A..91H}.
Using the value, we can calculate $R_{\rm B}=1.7\times10^{10}\,{\rm cm}$ from equation (\ref{eq:bondi}).
We confirm that the Alfv\'{e}n radius is smaller than the Bondi radius ($R_{\rm A}<R_{\rm B}$), between which the quasi-spherical shell can be formed.
Even in the case of a BeXB, our conclusion remain unchanged. 
Assuming the source distance of 5.3 kpc, as inferred for a BeXB, $R_{\rm A}$ is calculated to be $2.2\times10^{9}\,{\rm cm}$. 
Since the wind velocity of BeXBs is typically lower than that of supergiants, the $R_{\rm B}$ becomes even larger, making it satisfy the condition $R_{\rm A}<R_{\rm B}$.
The quasi-spherical shell exchanges angular momentum with the NS magnetosphere through convective motions. This process enables a more efficient transfer of angular momentum from the NS than in other accretion regimes, leading to a much longer equilibrium spin period.
This accretion regime has also been suggested to drive the SgXB 4U\,1909$+$07 \citep{2026ApJ..1000..287C}, although it requires a higher wind velocity than what has been observed \citep{2020MNRAS.498.4830J}.
Determining the wind velocity of \AXJ is helpful for understanding the shell structure.
\par
In this accretion regime, the matter stored in the shell free-falls from the $R_{\rm A}$, and its free-fall timescale $t_{\rm ff}$ \citep{10.1111/j.1365-2966.2011.20026.x} is derived as
\begin{align}
t_{\rm ff}=\frac{R_{\rm A}^{3/2}}{\sqrt{2GM_{\rm NS}}}=2.7\,{\rm s}.
\end{align}
We detected the outburst with a duration of $t_{\rm outb}=9.5$\,days within the XRISM/Xtend observation, including at least two large flares in segment {\it B}, each lasting $t_{\rm flare}\sim 0.7$\,days. 
Both timescales are much longer than $t_{\rm ff}$. 
This suggests that the outburst was produced by the continuous accretion of a fraction of the shell onto the NS.
\par
During the outburst of \AXJ in 2024, we detected the Fe K$\alpha$ emission line at $6.5\,{\rm keV}$ in the spectrum. 
\citet{2014ApJ...786..127E} suggested that similar spectral features observed in the second-slowest X-ray pulsar 4U\,1954$+$319 arise from interactions with the quasi-spherical shell.
Future observations with XRISM/Resolve, which provides an unprecedented energy resolution of $\sim5\,{\rm eV}$ at $6\,{\rm keV}$ \citep{10.1117/1.JATIS.11.4.042023}, may allow detailed spectroscopic studies of the shell, including its composition and velocity structure, thereby providing a valuable test of the quasi-spherical settling accretion scenario.
%
%
%
\section{Conclusion} \label{sec:conclusion}
The HMXB \AXJ is known as the slowest X-ray pulsar with a spin period of $\sim10$ hours.
Thanks to the two-week observation by XRISM/Xtend in 2024, we serendipitously detected the outburst lasting $\gtrsim 9.5$ days from AX\,J1910.7$+$0917, which include several prominent flares.
We determined its spin period to be $(3.66\pm0.01)\times 10^4\,{\rm s}$ in the outburst, marking the longest period ever found for NS X-ray binaries.
\AXJ has displayed luminosity variations ranging from $\lesssim10^{34}$ to $1\times10^{36}\,{\rm erg}\,{\rm s}^{-1}$, and its spectrum has been well reproduced with an absorbed power-law with a Fe K emission line.
These characteristics support the classification of \AXJ as a wind-fed SgXB.
\AXJ should be a good laboratory for exploring the quasi-spherical settling accretion scenario through its slow rotation period and its low flare activity. 
%
%
%
\begin{ack}
We are grateful to Makoto Sawada and the members of the XRISM W49B target team for their generosity in sharing their valuable data.
We would also like to thank Tatehiro Mihara, Hitoshi Negoro, and Motoki Nakajima for their useful discussions.
We conduct our X-ray data analysis using software from HEASoft provided by High Energy Astrophysics Science Archive Research Center (HEASARC), which is a service of the Astrophysics Science Division at NASA/GSFC.
\end{ack}
%
%
%
\section*{Funding}
This work is supported by the Japan Science and Technology Agency (JST) Support for Pioneering Research Initiated by the Next Generation (SPRING) with Grant Number JPMJSP2138, the Japan Society for the Promotion of Science (JSPS) Grants-in-Aid for Scientific Research (KAKENHI) with Grant Number 25KJ0250 (M.Y.), 26K07118 (T.T.), 24H01812, 23K03459 (M.S.), and the Young Researchers Support Fund of Ehime University.

\bibliographystyle{aasjournal}
\bibliography{main}

\end{document}